\documentclass[9pt,twocolumn,twoside]{opticajnl}
\journal{opticajournal} 
\setboolean{shortarticle}{true}

\usepackage{lineno}

\title{Fast Wavefront Sensing using Digital Holography}

\author[1*]{Sherman J. Kisner}
\author[2]{Casey J. Pellizzari}
\author[3]{Dominic A. Flowers}
\author[2]{Tyler J. Hardy}
\author[4]{Gregery T. Buzzard}
\author[3]{Charles A. Bouman}
\affil[1]{High Performance Imaging, LLC}
\affil[2]{Department of Physics and Meteorology, United States Air Force Academy, USAFA, CO, USA}
\affil[3]{Departments of Electrical and Computer Engineering, and Biomedical Engineering, Purdue University, West Lafayette, IN, USA}
\affil[4]{Department of Mathematics, Purdue University, West Lafayette, IN, USA}
\affil[*]{Corresponding author: sjkisner@gmail.com}

\newcommand{\argmin}{\operatorname*{argmin}}

\newcommand{\RR}{{\mathbb R}}
\newcommand{\CC}{{\mathbb C}}
\newcommand{\D}{{\mathcal D}}
\newcommand{\N}{{\mathcal N}}

\begin{abstract}
We develop and validate Fast DH-MBIR, a high-throughput digital-holographic (DH) model-based iterative reconstruction (MBIR) algorithm for wavefront sensing. DH wavefront sensors can provide accurate estimates in challenging turbulence conditions, but existing reconstruction algorithms are often too slow for real-time adaptive optics. Fast DH-MBIR addresses this limitation using dynamic state initialization, surrogate-function updates, and a multi-stream graphics processing unit (GPU) implementation that overlaps memory transfers with reconstruction. These modifications reduce the number of expectation-maximization iterations required per measurement from hundreds or thousands to one or two. Using synthetic and experimental DH data, we demonstrate high-quality wavefront reconstruction at kHz frame rates, including processing rates up to 20 kHz on an NVIDIA RTX 6000 Ada GPU.
\end{abstract}

\setboolean{displaycopyright}{false} 

\begin{document}

\maketitle

Wavefront sensing (WFS) is a critical part of adaptive optics (AO) systems, and must operate with high bandwidth and low latency to keep up with rapidly changing turbulence.
Recent work showed that digital holographic (DH) WFSs can provide accurate wavefront estimates in challenging atmospheric conditions~\cite{thurman2008,tippie2010,pellizzari2017b,thurman2019,pellizzari2019a,pellizzari2020,banet2024,pellizzari2023,pellizzari2024,pellizzari2025}.
They offer several advantages over conventional sensors: robustness to scintillation in deep turbulence~\cite{banet2024,pellizzari2024,pellizzari2025}; higher resolution than Shack-Hartmann WFSs~\cite{spencer2018} without a point-source beacon; direct estimation of unwrapped wavefronts, avoiding phase-unwrapping errors; and 3D estimates that enable correction of anisoplanatic or deep turbulence~\cite{tippie2010,pellizzari2019a,banet2024,pellizzari2024,pellizzari2025}.
The limitation is speed: DH reconstruction algorithms are iterative and computationally expensive, making them impractical for real-time AO correction.

Existing DH WFS algorithms fall into two groups. Image-sharpening, or sharpness-metric-maximization, algorithms estimate the 2D or 3D phase by maximizing a sharpness metric on the reconstructed image~\cite{thurman2008,tippie2010,thurman2019,banet2024,pellizzari2025}.
Early versions of DH WFS took minutes for a 2D wavefront estimation~\cite{thurman2008} and hours for 3D wavefront estimation~\cite{tippie2010}, while more recent versions achieved $<1$~s in 2D~\cite{thurman2019} and a few seconds in 3D~\cite{pellizzari2025}. 
DH model-based iterative reconstruction (DH-MBIR) algorithms instead jointly estimate the wavefront and a speckle-free image in a Bayesian framework~\cite{pellizzari2017b,pellizzari2019a}, coupling physics and image models so that they perform well from a single frame with low signal-to-noise ratio in deep turbulence.
These algorithms have been demonstrated to run in under a minute in 2D~\cite{pellizzari2017b} and under two minutes in 3D~\cite{pellizzari2019a}. 
Later DH-MBIR variants~\cite{pellizzari2020,pellizzari2023,pellizzari2024} improved the modeling rather than the run time and are generally slower.

For AO systems operating in deep turbulence, the temporal response is characterized by the Greenwood frequency, \(f_G\), which depends on turbulence strength and transverse wind speed~\cite{spencer2021}. In challenging conditions, \(f_G\) can reach the order of \(1\)~kHz~\cite{dayton2024}. For conventional closed-loop AO, the WFS sampling rate should be substantially higher than the control bandwidth, with rates of roughly \(10\)–\(20\times f_G\) commonly required~\cite{holmes2022}. Thus, deep-turbulence correction can require WFS update rates of \(10\)~kHz or higher.  Although recent work reduced the computational cost of DH WFS algorithms by \(6\times\)~\cite{thurman2025}, existing methods have not demonstrated the multi-kilohertz update rates needed for real-time correction in these conditions.

In this work, we develop and demonstrate a new DH-MBIR algorithm, called Fast DH-MBIR, that is capable of estimating high-resolution wavefronts with bandwidths of up to 20 kHz. 
To achieve this bandwidth, we introduce three primary techniques: dynamic state initialization, in which each frame is initialized from the previous frame's estimates, reducing the iterations needed per measurement from hundreds or thousands to one or two; surrogate-function updates that reduce the computational cost of each iteration; and a multi-stream graphics processing unit (GPU) implementation that overlaps memory transfers with reconstruction.
Building on our earlier work~\cite{sridhar2020,Sheikh2023}, we focus here on 2D, or isoplanatic, wavefronts, which are directly useful for the many AO systems that drive a single deformable mirror, and we believe the method can scale to 3D WFS.

\paragraph{The DH-MBIR Algorithm.}
For a DH system using an off-axis image plane recording geometry (IPRG)~\cite{spencer2017,spencer2018}, we model the complex-valued pupil estimate from one DH measurement as
\begin{equation}
\begin{aligned}
	\label{eq1:Data}
	y =  A_{\phi} g + w,
\end{aligned}
\end{equation}
where $g\in \mathbb{C}^{M}$ is the complex-valued object reflection coefficient, $w \in \mathbb{C}^{M}$ is the complex-valued measurement noise with noise variance $\sigma_w^2$, and $A_{\phi} \in \mathbb{C}^{M\times M}$ is a linear transform that accounts for the propagation and measurement geometry~\cite{pellizzari2019a}. 
This transform depends on the phase errors, $\phi$, caused by atmospheric turbulence, which we model as a single-plane isoplanatic correction at the pupil.
As a result, our linear transform becomes $A_{\phi}= \D (a) \D (e^{j\phi}) F$, where $F \in \CC^{M \times M}$ is a 2D fast Fourier transform (FFT) and $a$ is the aperture mask. 
Here, we use the notation $\D(a)$ to denote a diagonal matrix formed by a vector $a$.
Details on the general structure of $A_\phi$ are provided in App. A of Ref.~\citenum{pellizzari2019a}.

DH-MBIR uses a Bayesian framework to jointly estimate the phase errors, $\phi$, and the real-valued speckle-free image, known as the reflectance, $r$.  The reflectance is the expected value of the speckled image $|g|^2$, given by $r = E[|g|^2|r]$, where the expectation is conditioned on the random variable $r$. See Refs.~\citenum{Goodman06,pellizzari2017b} for additional information about the relationship between $g$ and $r$. Since the data given by Eq.~(\ref{eq1:Data}) is linearly related to $g$ but not to $r$, we use the expectation maximization (EM) algorithm to simplify the cost function for DH-MBIR, making the approach practical.

Using \eqref{eq1:Data}, the DH-MBIR forward model is $y|g,\phi \sim \CC\N (A_{\phi} g, \sigma_w^2 I)$, and we assume $g$ is complex Gaussian with zero mean and covariance $\D (r)$, so that $g|r \sim \CC\N (0, \D (r))$ (see Section 1.A of the Supplement).
From these two equations, we seek the maximum a posteriori estimate of $r$ and $\phi$ given by
\begin{equation}
(\hat{r}, \hat{\phi}) = \argmin_{r, \phi}  \left\{ -\log \int_{\CC^{M}} p(y| g,\phi ) \, p(g|r) \, p(r) \, p(\phi) dg \right\} \ ,
\label{eq:MAPestimate}
\end{equation}
where $p(r)$ and $p(\phi )$ are the prior distributions of the reflectance and phase, respectively, assumed to be independent of each other.
We model these priors as Markov random fields (MRFs)
\begin{align}
\label{eq:ReflectancePrior}
p(r) &= \frac{1}{Z_r} \exp \left\{ - \sum_{s,j} b_{s-j} ( r_s - r_j )^2 \right\} \ ,\\
\label{eq:PhasePrior} \,
p(\phi) &= \frac{1}{Z_\phi} \exp \left\{ - \sum_{s,j} h_{s-j} ( \phi_s - \phi_j )^2 \right\} \ .
\end{align}
Unlike initial work presented in Ref.~\citenum{sridhar2020}, we structure \eqref{eq:PhasePrior} to model the phase as if it is unwrapped.
Section 1.B of the Supplement shows that this reduces impulsive phase noise.

The DH-MBIR algorithm assumes that $F$ is an orthonormal FFT and that $a\approx1$, leading to an orthonormal linear transform, $A_\phi^H A_\phi \approx I$.
\footnote{Standard FFTs are not orthonormal. For an image with $M$ pixels, the orthonormal 2D FFT is given by $\frac{1}{\sqrt{M}} F_{for}$ and its inverse is given by $\sqrt{M} F_{inv}$, where $F_{for}$ and $F_{inv}$ are standard forward and inverse FFTs.} 
With these assumptions, the solution to \eqref{eq:MAPestimate} can be computed with the iterative EM algorithm, which leverages the posterior distribution of $g$ given $y$, $r$, and $\phi$. We show a single iteration of the EM algorithm in Algorithm~\ref{alg:EM_algo}.

\begin{algorithm}[!ht]
\caption{EM Iteration for DH-MBIR} 
\label{alg:EM_algo}
\begin{algorithmic}[1]

\State{EM$(r',\phi') \ : $} 
\State{// E-step: Compute Posterior mean $\mu$ and covariance $C$ }
\State{$c \gets \frac{r^\prime \sigma_w^2 }{ r^\prime + \sigma_w^2 } $}
\State{$\mu = (c/\sigma_w^2) \odot A_{\phi'}^H y$} 
\State{$z=F \mu$}

\State{// M-step: Reflectance update} 

\State{$\begin{aligned} 
r \gets \argmin_{r \in \RR_+^{M}} \left\{ \mbox{sum} \left( \frac{|\mu|^2 + c }{r} + \log r \right) 
- \log p(r) \right\} 
\end{aligned}$} \label{line:M_step_r}

\State{// M-step: Phase-error update}
\State{$\phi \gets \argmin_{\phi} \left\{ -\frac{2}{\sigma_w^2} \text{Real}\left( y^H \D(e^{j\phi}) z \right) - \log p(\phi) \right\} $} \label{line:M_step_phi} 

\State{Return$(r,\phi)$}

\end{algorithmic}
\end{algorithm}

Notice that the E-step requires an inverse FFT in line~4 and a forward FFT in line 5. 
This computation is fundamental to the algorithm.
However, as demonstrated in our initial work~\cite{sridhar2020}, the M-steps of lines~\ref{line:M_step_r} and~\ref{line:M_step_phi} can be dramatically accelerated by using surrogates for the functions being minimized. With these speedups and careful implementation on a GPU, the EM update can be implemented so that the computation time is dominated by the 2 FFTs of the E-step.

\paragraph{Fast Reflectance Update.}
To compute the M-step of line~\ref{line:M_step_r}, we do a single update of each pixel in $r$. Each pixel, $r_s$, is updated using a surrogate function for the MRF prior, $p(r)$.
For simplicity, we present the quadratic case corresponding to a Gaussian prior here, and in this case the update is given by
\begin{equation}
r_s \gets 
\text{clip} \left[
-\left ( \frac{\theta_1 - \sum_{j \in \partial s} b_{s-j} r_j  }{\theta_2 + \sum_{j \in \partial s} b_{s-j} } \right)
, [0, \infty) \right],
\label{eq:r-LID-final}
\end{equation}
where 
\begin{equation}
\theta_1 = -\frac{(|\mu_s|^2 + c_s)}{(r_s^\prime )^2} + \frac{1}{r_s^\prime } , \ \  
\theta_2 = \frac{1}{(r_s^\prime )^2} \frac{2|\mu_s|^2 + 2 c_s - r_s^\prime }{ r_s^\prime } \ ,
\end{equation}
and $r_s^\prime$ is the value of $r$ before updating.
The details of the non-Gaussian update are given in \cite{sridhar2020}.

\paragraph{Fast Phase Update.}
To make the phase update fast, we apply a second-order Taylor expansion to the cosine in line~\ref{line:M_step_phi} of Alg.~1, which yields a quadratic surrogate in $\phi_s$ (see Section 1.B of the Supplement for the derivation).
The resulting phase update is
\begin{equation}
\begin{aligned}
m_s &\gets | 2y_sz_s^*/\sigma_w^2 | \\
\psi_s &\gets \arg( y_sz_s^* ) \\
\phi_s &\gets
\dfrac{m_s (\psi_s ) + 2 \sum_{j \in \partial s}  h_{s-j} \phi_j }
{m_s+ 2 \sum_{j \in \partial s}  h_{s-j}} \ .
\end{aligned}
\label{eq:Exact-Phase-Update}
\end{equation}

\paragraph{Dynamic Initialization and Convergence.}
\begin{figure*}[!ht]
\centering
\includegraphics[width=0.75\textwidth]{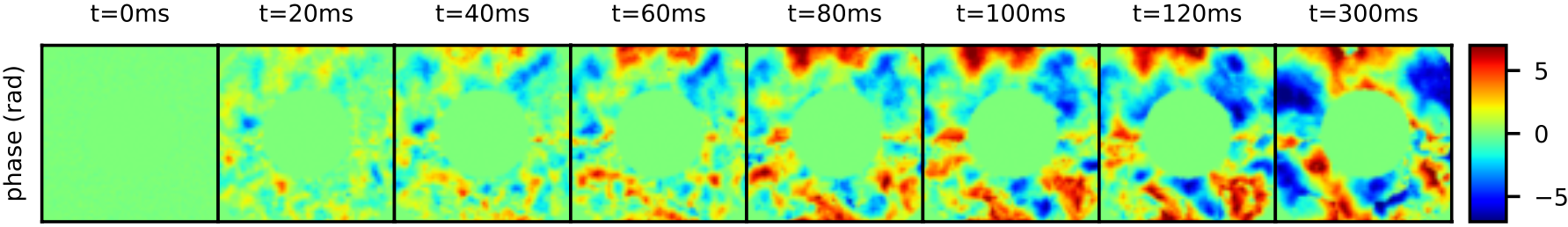}
\includegraphics[width=0.75\textwidth]{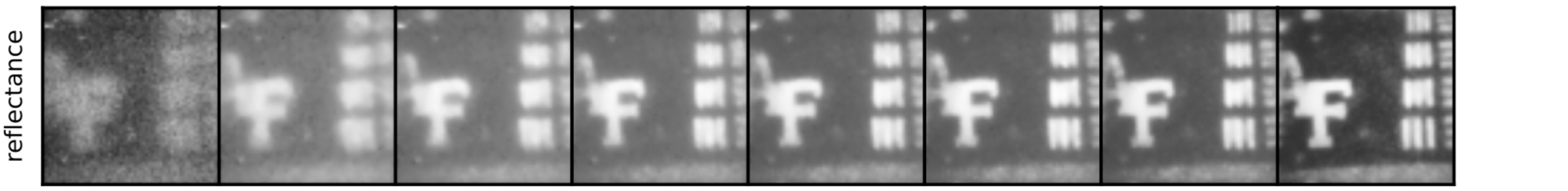}
\caption{Fast DH-MBIR phase (top) and reflectance (bottom) estimates over time for a laboratory DH system with heat-induced turbulence (see "Visualization 1" in the supplementary materials for a full video).}
\label{fig:phz_series}
\end{figure*}

For DH-MBIR to perform at high processing rates (> 10 thousand frames per second, or kfps), a fundamental limiting factor is the number
of iterations required for the estimates to converge.
As we will show, single iterations can be executed in the $50 \mu \mathrm{s}$ range.
However, we observe single-shot DH-MBIR requiring several hundred iterations to
fully converge~\cite{pellizzari2017b}.
Data acquired at high frame-rates has an advantageous property in this respect, which is an
often high degree of correlation in the true phase and reflectance between successive acquisitions.
In this work we apply the simple but effective method of using the previous reflectance and phase
reconstructions as the initial conditions in processing the current frame,
and we demonstrate on real and simulated data that convergence can be achieved and maintained
with only one or two iterations per image.

\underline{Reconstruction methods:}
We apply the DH-MBIR algorithm, listed in Alg.~\ref{alg:EM_algo}, to estimate the reflectance and phase
for each frame in a data stream.
The first frame is initialized with uniform phase
($\phi=0$; in this work we consider only an {\em isoplanatic}, or single-plane, phase model)
and a noisy reflectance derived from back-projecting the complex data, $y$,
to the object plane ($r\gets |A_{\phi}^H y|^2$).
If processing off-line, this initial frame could be run with as many iterations as needed for full convergence.
However, the interest here is real-time processing, so we apply the same small number of iterations (1 or 2)
to all frames starting from the first.
Each frame is processed in sequence, and the results of each are used as the 
initial condition for the next frame.

\underline{Measured data:}
We applied the above methods to reconstruct phase and reflectance images for a
high-frame-rate DH system, described in Section 1.C of the Supplement and~\cite{hardy2024}.
A low-power 532-nm laser was split into reference and propagation paths to illuminate a bar chart
target at 52-m range.
The reflected light was collected with a Celestron C8 (20.3-cm aperture) telescope,
and recorded with a Phantom v2011 camera at 5 kHz or 10 kHz.
Turbulence was generated using heated airflow across the propagation path in front of the aperture.

Figure~\ref{fig:phz_series} shows a sampling of the phase and reflectance estimates from the
laboratory data.
We observe the estimates converging after an initial ramp-up period.
We can also observe the flow of the phase perturbations, in this case principally
from right to left.
(See Section 1.D of the Supplement for full videos of the phase/reflectance estimates).

\underline{Simulated data:}
To assess reconstruction quality, we simulated a DH system with an off-axis IPRG.
The simulation methods are detailed in \cite{schmidt2010,pellizzari2017b,pellizzari2019a,srinath2015},
and in Section 1.C of the Supplement.
Briefly, we generated DH sequences perturbed by frozen-flow turbulence using Kolmogorov phase screens ($D/r_0=10$),
an isoplanatic propagation model, sampling rate of $f_s=10$~kHz, and Greenwood frequency of $f_G=100$ Hz.
We repeated the simulation for 8 random seeds to assess average performance.

\begin{figure}[!ht]
\centering
\includegraphics[width=0.8\columnwidth]{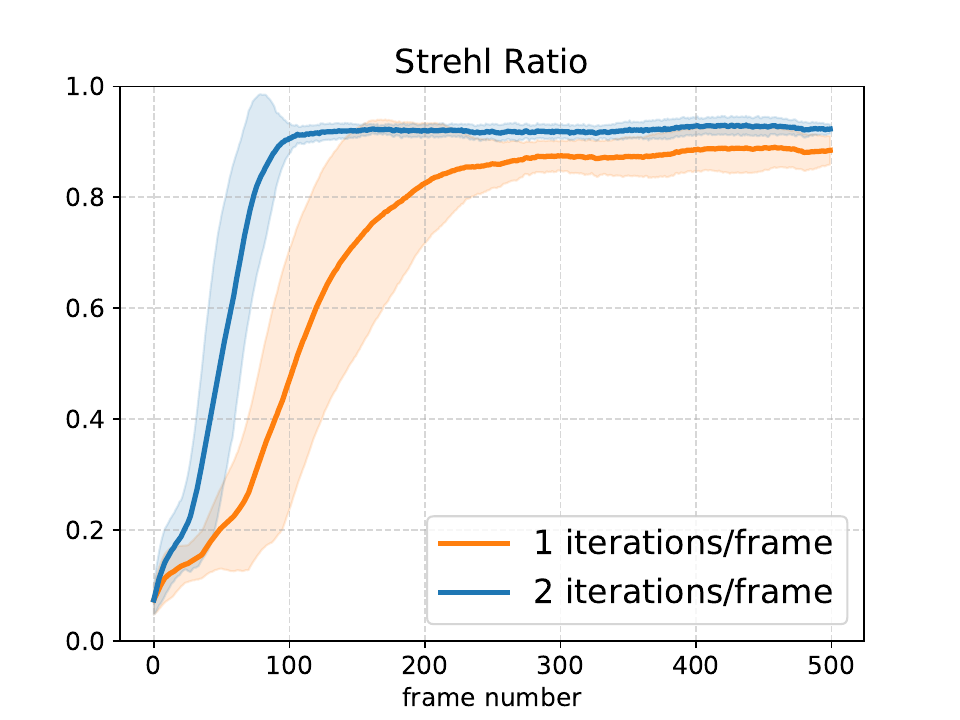}
\caption{Strehl ratio on simulated DH sequences with 1 or 2 iterations per frame, averaged over 8 trials; shading is $\pm$~one standard deviation.}
\label{fig:strehl_avg}
\end{figure}

After processing the simulated data sequences, we plotted the peak Strehl ratio~\cite{pellizzari2019a} 
versus frame number (Fig.~\ref{fig:strehl_avg}).
The solid lines represent the average over the 8 trials, and the shaded regions represent one
standard deviation above and below the average.
We observe that even when reconstructing with only one EM iteration per frame, the phase reaches and maintains
a high Strehl value (\textasciitilde 0.9).
Two iterations result in a more rapid convergence, and a slightly higher Strehl overall (0.93 vs. 0.89).

Convergence with so few iterations depends strongly on the temporal correlation of the data.
Lower frame rates, faster turbulence, and rapidly changing targets all reduce inter-frame
correlation, and may require additional EM iterations or a better initialization of the
reflectance~\cite{Sheikh2023} or phase~\cite{bouman2022}.
Since our interest here is real-time processing, we use a low-cost initialization to reduce
latency and maximize the processing rate.

\paragraph{Efficient Computation.}
Here we focus on a CUDA/C~\cite{cuda} implementation that enables real-time DH-MBIR
in high-frame-rate applications.
In addition to the model approximations and convergence properties described above,
several considerations specific to the coding are required to achieve real-time processing rates.
We describe the more significant points here, followed by processing time measurements.
Further details and CUDA code are included in Section 1.E of the Supplement.

First, the coding is structured to perform all DH-MBIR steps on the GPU
without requiring intermediate calculations being communicated back to the host.
Only incoming data and output phase/reflectance estimates are communicated between the
GPU and host computer during operation, and this is done in a manner so as not to 
reduce the processing rate.
Second, we minimize the time spent between EM iterations and between frames.
Effectively, the only operation performed in processing an entire data stream is the EM update
in Alg.~\ref{alg:EM_algo}.

\begin{figure}[!ht]
\centering
\includegraphics[width=0.99\columnwidth]{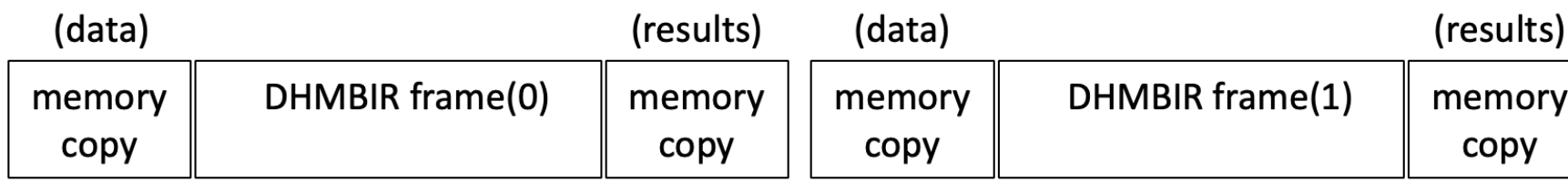}
\includegraphics[width=0.99\columnwidth]{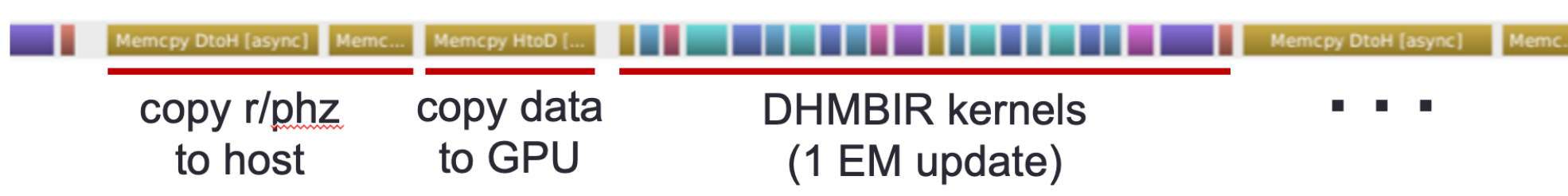}
\caption{Instruction sequence (top) and processor activity (bottom) for single-stream synchronous processing.
During data transfers (gold) between host and GPU, the GPU processors are idle.}
\label{fig:single_stream}
\end{figure}

A primary challenge for using GPUs in real-time, high-frame-rate
applications is the time required to communicate data between the GPU and host computer.
Figure~\ref{fig:single_stream} shows the task sequencing in processing a data stream, which repeatedly
1) copies a single camera acquisition to the GPU,   
2) runs $n$ EM updates, and
3) copies the output phase/reflectance estimates back to the host.  
By default, these tasks would run {\em synchronously}, meaning each one completes before the next begins.
As we can observe in Fig.~\ref{fig:single_stream}, this operation results in the GPU streaming multiprocessors (SMs)
sitting idle during the time incoming data and output results are copied on and off the GPU.

\begin{figure}[!ht]
\centering
\includegraphics[width=0.99\columnwidth]{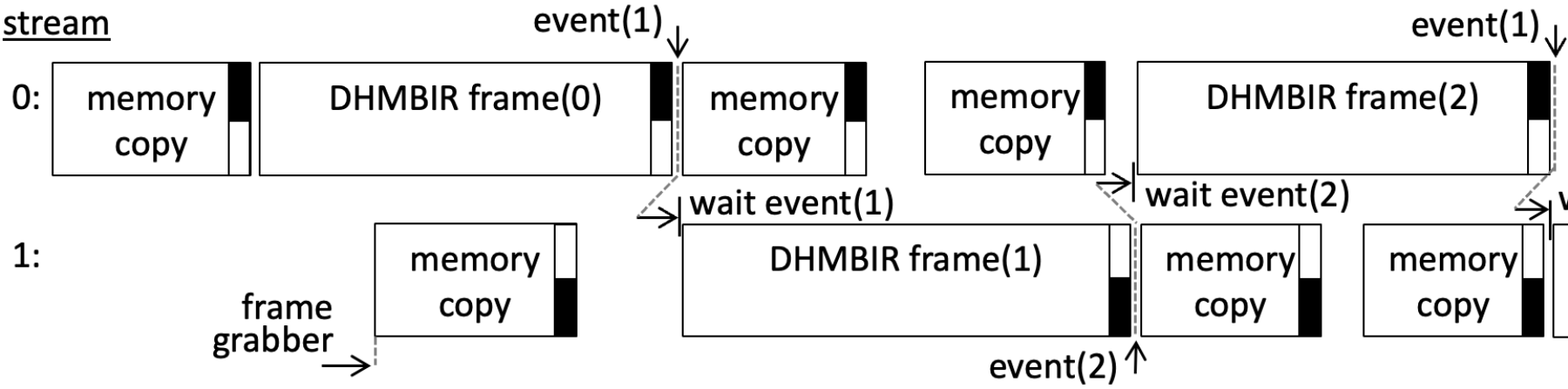}
\includegraphics[width=0.99\columnwidth]{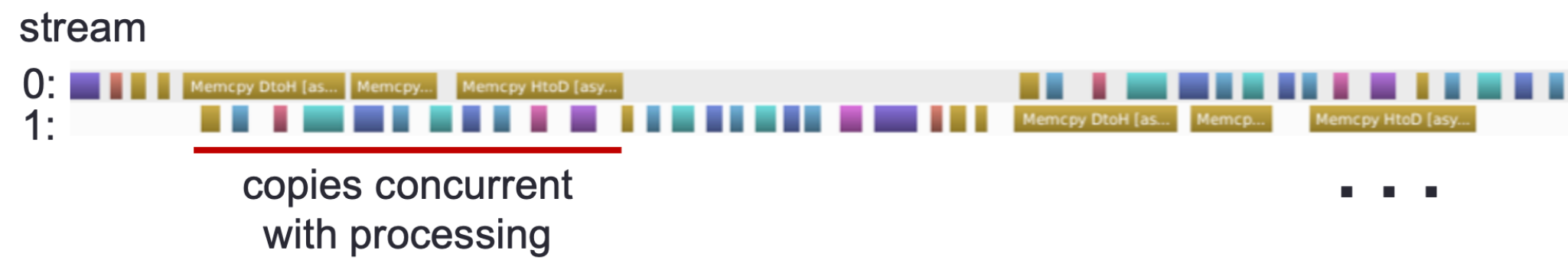}
\caption{Instruction sequence (top) and processor activity (bottom) for
a multi-stream GPU implementation that overlaps data transfers (gold) with the EM update kernels (multi-color),
increasing processor occupancy and throughput.}
\label{fig:multi_stream}
\end{figure}

This communication time can be hidden using {\em asynchronous} transfers and CUDA {\em streams}, which
allow concurrent kernel execution and memory transfer.
Figure~\ref{fig:multi_stream} shows a design that assigns each incoming frame alternately to one
of two streams. 
While the SMs reconstruct one frame, the next frame's data is fetched 
so that execution proceeds immediately.
Additionally, copying the results back to the host does not introduce any delay in processing.
Execution within each stream is synchronous, so issuing the sequence ({\em fetch}, {\em process},
{\em send}) contains the necessary barriers ensuring the relevant data is in place before any action on it.
The only additional control signal is a {\em wait} that delays reconstruction until the frame is
initialized from the previous frame in the alternate stream.
CUDA code for this implementation is provided in Section 1.E of the Supplement.

\paragraph{Reconstruction Timing.}
\begin{table}[!ht]
\centering
\renewcommand{\arraystretch}{1.0}
\begin{tabular}{cccc}
\rule[-1ex]{0pt}{3.5ex}
Grid, iterations & Proc. time & Time/frame & Proc. rate \\ \hline
\rule[0ex]{0pt}{2.5ex}
$128^2$ , \ 1 & 77 ms  & 50 $\mu \mathrm{s}$ & 20.0 kfps \\
$128^2$ , \ 2 & 142 ms & 92 $\mu \mathrm{s}$ & 10.9 kfps \\
$256^2$ , \ 1 & 88 ms  & 57 $\mu \mathrm{s}$ & 17.5 kfps \\
$256^2$ , \ 2 & 138 ms & 90 $\mu \mathrm{s}$ & 11.1 kfps \\
$512^2$ , \ 1 & 235 ms & 152 $\mu \mathrm{s}$ & 6.6 kfps \\
$512^2$ , \ 2 & 272 ms & 176 $\mu \mathrm{s}$ & 5.7 kfps
\end{tabular}
\caption{DH-MBIR processing rates on an NVIDIA RTX 6000 Ada GPU, for a stream of 1545 frames 
reconstructed sequentially.
The experiment was repeated for different grid sizes,
and for different numbers of iterations per frame.}
\label{tab:timing}
\end{table}

The GPU DH-MBIR implementation described above was timed on an NVIDIA RTX 6000 Ada
(Table~\ref{tab:timing}).
We processed a full laboratory data sequence (Fig.~\ref{fig:phz_series}),
and measured the time from start to finish, which includes the small lags between frames due to initialization.
We repeated the measurements for three different grid sizes ($128^2$, $256^2$, $512^2$),
and two different numbers of iterations per frame (1 or 2).

The main takeaways from the timing experiments are that we are able to process $256^2$ grids at well over
10 kfps, and $128^2$ grids up to 20 kfps.
Note that we are not currently including the demodulation of the camera image in the pipeline,
which would be handled differently for each application,
and is generally a much less expensive operation than the DH-MBIR estimation.

\paragraph{Conclusion.}
We presented Fast DH-MBIR, which combines dynamic state initialization, surrogate-function updates, and a multi-stream GPU implementation to reduce DH-MBIR to one or two EM iterations per frame. On both simulated and laboratory data the algorithm reaches and maintains a high Strehl ratio, while sustaining processing rates of 20 kfps at $128^2$ and 17.5 kfps at $256^2$, bringing DH wavefront sensing into the kHz regime required for deep-turbulence AO. Extending the approach to 3D, anisoplanatic wavefronts is the natural next step.

\begin{backmatter}

\bmsection{Acknowledgments} This work was sponsored by the Department of the Air Force, United States
Air Force Academy, the Joint Directed Energy Transition Office, and the Army. This work is approved for public release; distribution is unlimited.  Public Affairs release approval \# USAFA-DF-2025-XX.
The opinions, findings, views, conclusions or recommendations contained herein are those of the authors and should not be interpreted as necessarily representing the official policies or endorsements, either expressed or implied, of the United States Air Force Academy or the U.S. Government.

\bmsection{Disclosures} The authors declare no conflicts of interest.

\bmsection{Supplemental document}
See Supplement 1 for supporting content.

\end{backmatter}

\bibliography{all}


\end{document}